\documentclass[runningheads]{llncs}
\usepackage[T1]{fontenc}
\usepackage{multirow}
\usepackage{enumitem} 
\usepackage[table]{xcolor}
\usepackage{colortbl}
\usepackage{url}
\usepackage{newtxtext}    
\usepackage{wrapfig}   %
\usepackage{soul}
\usepackage{xcolor} 
\usepackage{hyperref}       %
\usepackage[varvw]{newtxmath}       
\usepackage[numbers,sort&compress]{natbib}
\usepackage{graphicx}
\begin{document}
\title{How to Train Your Recommender: Ensuring Long-term Fairness}
\author{Tahsin Alamgir Kheya\thanks{Corresponding author} \orcidID{0009-0001-2481-2877}  \and
Thommen George Karimpanal\orcidID{0000-0001-8918-3314} \and
Mohamed Reda Bouadjenek \orcidID{0000-0003-1807-430X} \and
Sunil Aryal\orcidID{0000-0002-6639-6824}}
\institute{Deakin University, Geelong, VIC, Australia \email{\{t.kheya,thommen.karimpanalgeorge,reda.bouadjenek,sunil.aryal\}@deakin.edu.au}}

%
%
%
%
\maketitle              
\begin{abstract}
Recommendation systems shape our online experience by filtering vast item spaces based on our preferences. 
However, these systems can inadvertently manifest societal biases, especially as user–item interactions evolve over time, e.g., as users repeatedly engage with biased recommendations or as exposure patterns shift due to feedback loops.
While most research on fair recommendation systems relies on static fairness solutions such as regularization or re-ranking, fairness in recommendations is inherently dynamic.
Indeed, as interactions unfold, bias can accumulate and diverge within the training data, which the model may internalize, ultimately leading to recommendations that compound unfairness.
Existing temporal fairness methods tend to address either consumer-side or provider-side fairness in the recommendations. 
Additionally, they can overlook bias in certain item categories, making their fairness schemes too shallow. 
In this work, we introduce a temporal, category-aware fairness constraint designed to mitigate bias as it emerges and evolves throughout the recommendation trajectory.
Our method integrates fairness objectives into reinforcement-learning-based recommenders, enabling explicit long-term control over exposure patterns across both sensitive user groups and item categories.
We evaluate our approach across multiple datasets, including ML100K, ML1M, and a curated genre-enhanced LastFM1K dataset, and across several recommendation models. 
Our results show that the proposed method effectively reduces stereotypical biases while maintaining high recommendation quality.
\end{abstract}
\keywords{Fairness in Recommendation Systems \and
Temporal Fairness \and 
Long-Term Fairness \and  
Reinforcement Learning.}
\section{Introduction}
Recommendation systems play a vital role in our lives by personalizing items for us based on our preferences. From discovering movies to finding jobs, we rely on them extensively in our everyday lives. With their help, users can avoid information overload and get diverse and personalized content. However, these systems do not just reflect user preferences; they actively influence them. Through repeated exposure and feedback loops, recommended items shape future interactions, making their impact inherently sequential and long-term.
Despite their usefulness, these systems can also inadvertently amplify societal biases, for instance, by recommending items differently based on sensitive attributes such as gender or age. 
For example, job recommenders may favor high-salary engineering roles for male users and administrative roles for female users with similar qualifications \cite{10.1145/3442381.3450077,datta2014automated,10.1145/3849704}.
Despite substantial progress in recommender fairness \cite{10.1145/3531146.3533238,10.1145/3460231.3473897,wang2023survey}, it remains an active research area. Many mitigation methods treat fairness as a static property, using one-time interventions such as re-sampling \cite{Melchiorre21,miron_evaluating_2021,iosifidis2020faefairnessawareensembleframework}, fairness-aware regularization \cite{10.1145/3696410.3714528,10.5555/3294996.3295052}, or re-ranking \cite{kheya2025biasvsbias,10.1145/3292500.3330691,10.1145/3292500.3330745}. While these can reduce disparities at a given time-step, they do not explicitly model how recommendations and user feedback evolve, allowing bias to re-emerge and accumulate over time.

\begin{figure*}[t]
    \centering
    \includegraphics[width=0.8\textwidth]{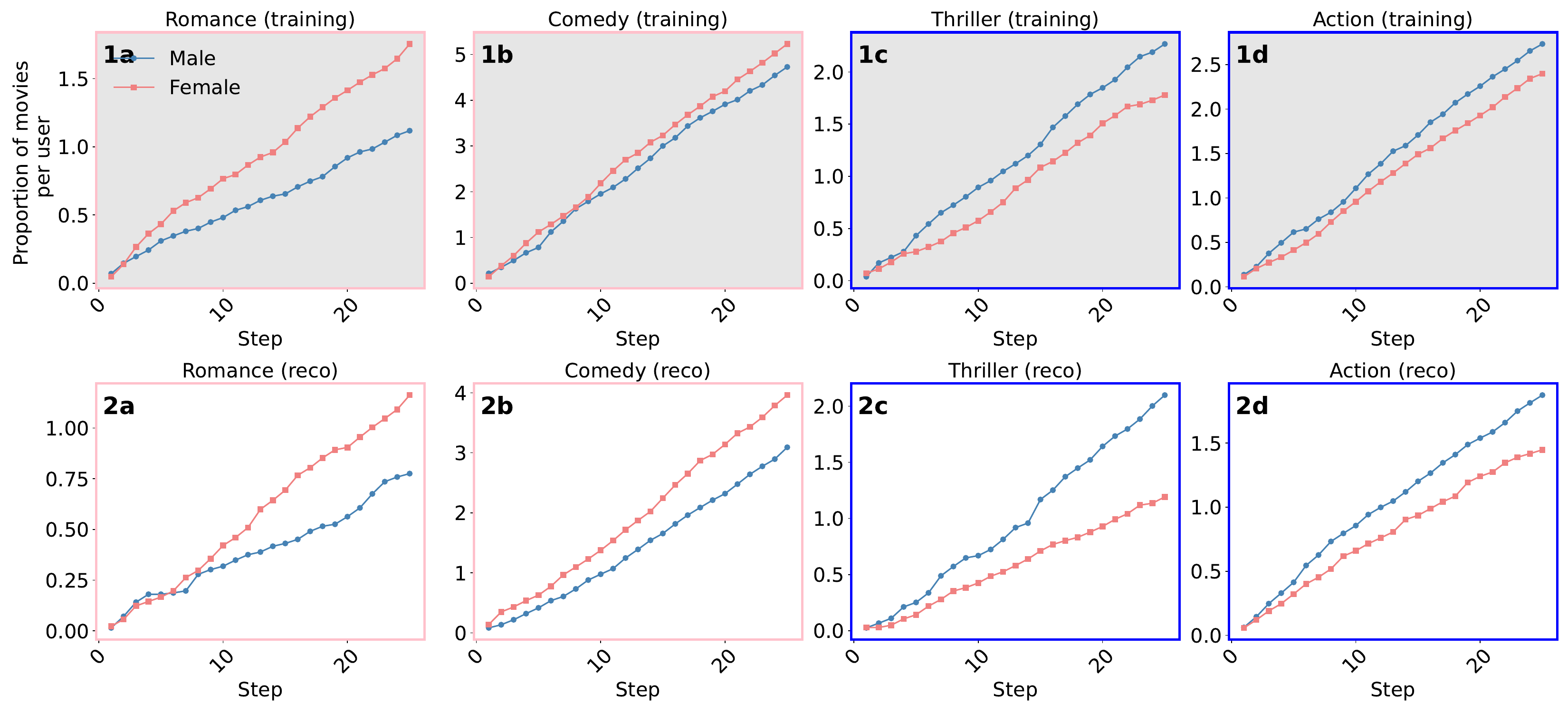}
    \caption{
    Distribution of stereotypical movie genres recommended to users of two genders. Gray plots show the average genre distribution in the timestamp-ordered training data; white plots show the average genre distribution of recommendations over 25 steps, where step \(k\) considers the top-\(k\) items. }
    \label{fig:compare_genre}
\end{figure*}

We model recommendation fairness dynamically rather than as a one-time intervention, as is common in batch settings \cite{wang2023survey}. Figure~\ref{fig:compare_genre}, illustrates this by comparing the genre distributions of users' training interactions with those of top-$k$ recommendations from a matrix factorization model. Following \cite{10.1145/3696410.3714528}, we use equal numbers of male and female users and average genre proportions within each group for comparison.
The figure highlights several key observations about how bias emerges and intensifies over time:
\begin{enumerate}[label=(\roman*),leftmargin=*, labelsep=0.5em, itemsep=0.2em, parsep=0pt]
\item User–item interactions collected over time exhibit unequal genre preferences across demographic groups, indicating that bias is present in the data used to train the models;
\item The disparity between groups grows over time; for example, the proportion of romance movies watched by female and male users gradually diverges (Figure 1(a)), highlighting that fairness issues evolve over time rather than remaining fixed.
\item Finally, as documented in prior work \cite{10.5555/3157382.3157584,10.1145/3287560.3287572,kheya2024pursuitfairnessartificialintelligence}, models naturally pick up on these patterns and reproduce them in their outputs by amplifying them (Figures 2(a)-2(d)).
\end{enumerate}
Prior work on temporal fairness has primarily focused on either the consumer side \cite{10.24963/ijcai.2024/432,10.1145/3351095.3372878, 10.1145/3477495.3531913, 10.1145/3495163} or the provider side \cite{10.1145/3437963.3441824,morik2020controlling,10.1145/3406522.3446033}. 
Consumer-side approaches also commonly use binary sensitive attributes, limiting fairness assessment across attributes such as age \cite{10.5555/3157382.3157469}.
We address these gaps by jointly modeling \textit{multi-valued user attributes} and \textit{item categories} to assess and mitigate category-level bias over time.
Building on this formulation, we introduce a temporal fairness constraint that considers both consumer- and provider-side fairness. We implement this constraint within a Reinforcement Learning or RL-based \cite{sutton1998reinforcement} recommendation framework, enabling fairness objectives to be optimized alongside recommendation utility over multiple interaction steps. We evaluate our approach across multiple datasets and models and release a genre-enhanced subset of LastFM 1K\footnote{http://ocelma.net/MusicRecommendationDataset/lastfm-1K.html} for future category-aware fairness research.
 
The main contributions of this work can be summarized as follows:
\begin{itemize}
\item We formulate recommendation fairness as a temporal problem, accounting for bias accumulation and amplification through user-item interactions.
\item We propose a temporal, category-aware fairness constraint that jointly considers consumer- and provider-side fairness, multi-valued sensitive attributes, and item categories.
\item We integrate the constraint into RL-based recommenders to jointly optimize long-term relevance and fairness.
\item We evaluate our approach on ML100K, ML1M, and a genre-enhanced LastFM1K dataset, showing reduced long-term bias with limited impact on recommendation quality.
\end{itemize}
The code of all models, including records of the hyperparameters used, along with the preprocessed datasets, can be accessed here: \url{https://anonymous.4open.science/r/how_to_train_your_recommender-D344/README.md}
\section{Bias Amplification Through Sequential Recommendation}
Recommender systems do not only reflect users' preferences; through repeated exposure, they can also shape them. When a system learns that a demographic group has historically consumed some item categories more than others, it can narrow recommendations toward categories associated with that group, such as action and thriller for men or romance and drama for women (Figure~\ref{fig:compare_genre}). Recommendations that are consumed then become new training data, potentially reinforcing the original pattern. Thus, disparities can compound over the interaction trajectory rather than remain fixed.
Our intervention targets this feedback loop by incorporating category-level fairness directly into sequential policy optimization. Unlike static interventions such as re-sampling, regularization, and re-ranking, which can correct disparities at a given point in time, our approach penalizes biased category exposure as the recommendation policy evolves. The intended outcome is to reduce the amplification of demographic disparities while maintaining recommendation utility. We focus on movies and music because they provide publicly available, timestamped data with demographic annotations, while the same feedback dynamics could plausibly arise in higher-stakes domains such as job recommendation \cite{10.1145/3442381.3450077,datta2014automated}.
Our approach assumes that (i) recommendations influence subsequent consumption, as documented by prior work \cite{chaney2018algorithmic,10.1145/3340531.3412152}; (ii) category exposure provides a reasonable proxy for stereotyping; (iii) platforms have access to reliable sensitive attributes, which is not always the case; and (iv) platforms are willing to accept some utility loss, which may require regulatory or other incentives. More broadly, improvements in offline evaluation may not translate directly to deployment.
Possible Harms: Defining “stereotypical” preferences through data-derived sets and thresholds is also a normative platform choice that may reduce preferred recommendations for users whose tastes align with group-level patterns. Binary gender and fixed age bins further exclude identities outside these categories.
\section{Related Work}
\subsection{Fairness in Recommendations}
Our work focuses on CP-Fairness (focuses on both consumer and provider side fairness \cite{burke2017multisidedfairnessrecommendation}) by ensuring users from different sensitive groups are not recommended items primarily from stereotypical categories. Previous work has demonstrated how recommender systems are susceptible to learning biases relating to users' demographic attributes like age, gender, occupation, and more \cite{kheya2025biasvsbias,edizel_fairecsys_2020,neophytou2021revisiting, 10.1145/3696410.3714528}. In addition to user-related biases, item popularity, brands, and categories have also been identified as significant sources of bias in recommendations \cite{10.1145/3696410.3714528, kheya2025biasvsbias, 10.1145/3292500.3330707, Klimashevskaia_2024}. Researchers have been working on mitigating these biases by employing pre-processing \cite{10.1145/3289600.3291002,Dunkelau2020FairnessAwareML,Melchiorre21}, in-processing \cite{10.1145/3696410.3714528,10.1145/3292500.3330745,10.5555/3294996.3295052}, and post-processing techniques \cite{kheya2025biasvsbias,10.1145/3219819.3220088,10.1145/3531146.3533238}. While a lot of the works that were done to evaluate and mitigate bias do not account for the classes/categories of items being recommended, some prior work has examined and addressed the issue in a more granular way \cite{kheya2025biasvsbias,10.1145/3696410.3714528,10.1145/3240323.3240372,10.1145/3308560.3317595,10.1145/3626772.3657794,10.1145/3038912.3052612,10.1109/ASONAM55673.2022.10068703,10.1145/3799682.3840226}. 
\subsection{Long Term Fairness in Recommendations}
Borges et al. \cite{10.1145/3297662.3365798} address positional bias in sequential recommendations by varying item positions across sessions. Other work shows that ``rich-get-richer'' dynamics can amplify majority-group advantages over time in mixed-group networks \cite{10.1145/3514094.3534173}. Several approaches address provider-side fairness by allocating item exposure fairly over time \cite{10.1145/3437963.3441824,morik2020controlling,10.1145/3406522.3446033,10.1145/3695867,10.1145/3690653}. RL-based approaches have also been proposed for long-term fairness, including frameworks targeting demographic groups or item groups \cite{10.24963/ijcai.2024/432,10.1145/3351095.3372878,10.1007/978-3-030-47426-3_13}. FairSR \cite{10.1145/3495163} considers sequential fairness across demographic groups, while Fair-SRS \cite{10.1145/3488560.3502191} addresses CP-fairness through personalized diversity and exposure of unpopular items.
While these approaches consider fairness over time, they typically treat user groups and item exposure independently. In contrast, we model how exposure to specific item categories can reinforce stereotypes across demographic groups over time. We address this through temporal, category-level exposure across multi-valued sensitive attributes, targeting CP-fairness as disparities emerge and accumulate.

\section{Methodology}
\subsection{Long-Term Recommendation}\label{sec:longterm}
We model the RL-based recommender as a Markov decision process (MDP), defined by \(M = (S,A,P,R,\mu, \gamma)\), where \(S\) and $A$ are the state and action spaces, $P$ is the state-transition probability, $R$ is the reward function, $\mu$ is the initial-state distribution, and $\gamma$ is the reward discount factor. In RL, the aim is to learn a policy to maximize the expected discounted total return. For recommendation systems based on RL, we have:
\begin{itemize}
    \item State: A state \(s_t\), represents the user's most recent positively interacted items, along with additional user information that is learned through their embeddings \(e_u\).
    \item Action: An action \(a_t\) = {\(a_t^1,.., a_t^k\)} represents the recommendation list with \(k\) items.
    \item Reward \(r_{u,t}\): The reward given to the user based on the action taken. In our case, a reward of 1 is given for a relevant recommendation and 0 otherwise. 
    \item Cost \(z_{u,t}\): The cost penalty is calculated based on the fairness constraint. A cost value of 1 is assigned if the recommended item is biased and 0 otherwise.
\end{itemize}
Our framework builds on \cite{10.1145/3437963.3441824}, where an RL-based Recommendation framework with an Actor-Critic architecture is proposed for a CPO (Constrained Policy Optimization) model \cite{10.5555/3305381.3305384}. The Actor generates items to recommend by sampling "ideal" item embeddings from a Gaussian distribution, which is conditioned on the user's \(s_t\). State \(s_t\) itself is obtained using pre-computed user embeddings and user history embeddings obtained from a Gated Recurrent Unit (GRU) \cite{chung2014empirical}, which is based on recent interactions.
The state \(s_t\) can be defined as:
\begin{equation}
s_t = [e_u;\, h_{u,t}], \qquad h_{u,t} = \mathrm{GRU}(H_{u,t})
\end{equation}
Here \(e_u\) represents the user embedding and \(h_{u,t}\) represents the user's history as an embedding.  \(H_{u,t} = \{H^1_{u,t}, H^2_{u,t}, \ldots, H^N_{u,t}\}\) represents the most recent N items the user has interacted with. \(H_{u,t}\) is updated to reflect the most recent interaction by removing the oldest item and appending the newest one:
\begin{equation}
H_{u,t+1} =
\begin{cases}
\{ H^2_{u,t}, \ldots, H^N_{u,t},\, a^l_{u,t} \}, & r^l_{u,t} > 0,\\[6pt]
H_{u,t}, & \text{otherwise}.
\end{cases}
\end{equation}
Here, \(a^l_{u,t} \in a_t\) and is added to \(H_{u,t+1} \) only if it is relevant (\(r^l_{u,t} > 0\)). Where \(l\) is used to index an item in the recommended list of items of size $k$.
They use two Critics: one for reward optimization and one for cost constraints \cite{10.5555/3305381.3305384}. To explore a wider range of policy optimization techniques, we extend their work\footnote{Since the code (https://github.com/TobyGE/FCPO) from the authors was incomplete, we implemented the framework based on our understanding of their method.} and implement not only CPO but also PPO (Proximal Policy Optimization) \cite{schulman2017proximal} and REINFORCE algorithms \cite{williams1992simple}. We would like to emphasize that our fairness objective is fundamentally different to the one adopted in \cite{10.1145/3437963.3441824}, as our work addresses stereotypical category-aware bias. Moreover, we conduct a more comprehensive experimental evaluation that includes more RL models, datasets, and a systematic examination of a range of hyperparameters, including slate lengths for recommendations within each sequence. 
\subsection{Fairness Objective}\label{sec:metrics}
Our recommender system consists of these components:
\begin{itemize}
    \item $\mathcal{V}$: The set of items that are associated with one or more categories $c \in \mathcal{C}$ (the set of item categories in a dataset).
    \item $\mathcal{U}_{f}$: The set of users with sensitive attribute $F$ having the value of $f$ (for e.g. if F=\textit{Gender}, f=male/female).
    \item $R_u$ : List of items recommended to user $u$.
    \item $PC_{f}$: List of unique categories substantially preferred by the group of users with $F=f$ when compared to the other groups.
    \item $C$: A category matrix where $C_{j,c} = 1$ if category $c$ is associated with item $v_j$, and $C_{j,c} = 0$ otherwise.
    \item $C_{v}$: The list of categories associated with item $v$.
\end{itemize}
\subsubsection{Popularity based on Sensitive attributes}
Popularity bias occurs when recommendation systems favor popular items, creating a \textit{rich-get-richer} effect. Beyond overall popularity, categories may also be disproportionately exposed to particular user groups; for example, historical data may reflect greater consumption of action than romance movies among male users \cite{10.1145/3696410.3714528, kheya2025biasvsbias}. This will create a group-specific popularity bias, where users get recommendations based on their sensitive attributes like gender, age, etc. To identify the popular categories for each group (where groups are based on sensitive attribute $F$ with value \(f\)) in a way that can cause bias, we define Popular Categories (PC) as:
\begin{equation}
    PC_{f} = \left \{c \in \mathcal{C} \middle | \sum_{b \in \mathcal{F}_F \setminus \{f\}} (P_{c,f} - P_{c,b})>\delta \right \}
\end{equation}
 where we use the proportion of categories the group of users has interacted with. Here \(\mathcal{F}_F\) represents all groups of a particular \(F\) as a set.  The threshold \(\delta\) is defined by the practitioners (more on this in Section \ref{sec:exp}). The proportion can be measured using: 
\begin{equation}P_{c,f} = \frac{1}{|\mathcal{V}_f|} \sum_{v \in \mathcal{V}_{f}} \frac{C_{v,c}}{|C_{v}|}\end{equation}
where \(V_f\) represents all items that users of the sensitive attribute value \(f\) have interacted with. We follow the work by \cite{kheya2025biasvsbias, 10.1145/3477495.3531959,10.1145/3240323.3240372}, and employ the training set to determine these proportions.
\subsubsection{Exposure and Popularity Lift}
To quantify the bias that arises from the amplification of stereotypical categories, we adapt the concept of popularity lift \cite{10.1145/3383313.3418487} and define Stereotypical Popularity Lift:
\begin{equation}
SPL_{p \to q}(f) = \frac{SGAP_q(f) - SGAP_p(f)}{SGAP_p(f)} \end{equation} where \begin{equation}SGAP_p(f) = \frac{1}{|\mathcal{U}_f|}\sum_{u \in \mathcal{U}_f} \frac{\sum_{v\in V_u} \theta(v,f)}{|V_u|}\end{equation}
where \(V_u\) represents the past interacted items of the user \(u\). 
Similarly, we also measure the same value for recommended items:
\begin{equation}SGAP_q(f) =\frac{1}{|\mathcal{U}_f|}  \sum_{u \in \mathcal{U}_f} \frac{\sum_{v\in R_u} \theta(v,f)}{|R_u|}
\end{equation}
We represent past interactions and recommended interactions using \(p\) and \(q\) respectively. 
Here \(\theta(v, f)\) represents the stereotypical bias indicator for item \(v\) for users with sensitive attribute value of \(f\). To define stereotypical popularity we use the notion of exposure \cite{10.1145/3219819.3220088} in recommendations and make use of \(PC\):
\begin{equation}\theta(v, f) = \mathbf{1}\{ C_v \cap PC_f \neq \emptyset \}
\end{equation}
Past interactions provide a baseline for identifying whether recommendations amplify existing group-level bias. This allows us to capture differences in exposure to stereotypical item categories across groups defined by different sensitive attributes.  
To capture the overall magnitude of this stereotypical bias, we define Stereotypical Popularity Bias Lift (SPBL) and Stereotypical Popularity Bias (SPB), where we combine the bias scores for each group by summation over all groups (an idea that is analogous to \cite{10.1145/3477495.3532007}):
 \begin{equation} SPBL =\sum_{f \in \mathcal{F}_F}SPL(f)\end{equation} \begin{equation}SPB =\sum_{f \in \mathcal{F}_F}SGAP_q(f)\end{equation}
 It is important to note that \(SPBL\) implicitly represents the bias lift from the past interactions to recommended ones. Whereas \(SPB\) measures the value of bias in the recommendations.
\subsection{Long-Term Fairness}
For all implementations we utilize the reward function \(R(s_t, a_t, s_{t+1})\) and cost function \(Z(s_t, a_t, s_{t+1}, f)\) defined as:
\[
\begin{aligned}
R(s_t, a_t, s_{t+1}) \;=\; \sum_{l=1}^k \mathbf{1}\!(\, a_t^l \;\text{is relevant}\,) \text{  \&  }
Z(s_t, a_t, s_{t+1}, f) \;=\; \sum_{l=1}^k \theta(a_t^l, f)
\end{aligned}
\]
\subsubsection{PPO and Reinforce Models}
Having introduced our bias metrics, we next learn category-aware representations for users with different sensitive attributes. We formulate recommendation as a Multi-Objective Markov Decision Process (MOMDP), jointly optimizing two objectives: (i) recommendation relevance and (ii) bias reduction. We combine these objectives through linear scalarization to obtain the per-step utility:
\begin{equation}g_t = (1-w). r_t - w.z_t \end{equation}where \(w \in [0,1]\).
 Discounted utility is then defined as
\begin{equation}G_{t} = g_t + \gamma G_{t+1}\end{equation}
Here, the hyperparameter \(w\), controls the tradeoff between relevance and fairness in recommendations. And \(r_t\) and \(z_t\) represent the vectors of rewards and costs for all users for time step \(t\), respectively.
\subsubsection{CPO Model}
For choosing the constraint limit, we follow the work by \cite{10.1145/3437963.3441824} and use a threshold value \(\alpha\), such that the fraction of biased items in the recommended list of size $k$ is statistically bound by \(\alpha\):
\[\frac{Exposure(B_b)}{Exposure(B_0)}\le \alpha\] where \(Exposure(B_b)\) represents the number of items with categories that are considered biased. And \(Exposure(B_0)\) represents the number of items with other categories. As shown by \cite{10.1145/3437963.3441824}, this can be further simplified to 
\[Z(s_{t}, \alpha_{t}, s_{t+1}, f) \le \frac{\alpha}{1+\alpha}k = \alpha'k\] 

\section{Experimental setup and Results}
\subsection{Implementation details and baselines }\label{sec:exp}
For our experiments, we use a trajectory length of 10, with one item being recommended at each time step. The user and item embeddings are generated by training a PMF \cite{10.5555/2981562.2981720} model (we use Cornac's\footnote{https://cornac.readthedocs.io/en/latest/index.html} implementation).   The bias threshold \(\delta\) is chosen based on the observed variability of the delta scores across all categories (as a fraction of their standard deviation). This is done to ensure that only substantially larger magnitudes (compared to typical variations) across the categories are considered as evidence of bias. For examining how changing the constraint \(\alpha'\)\footnote{Because the constraint is active only when the policy cost exceeds the threshold, we set \(\alpha\) relative to the unconstrained policy's cost for each dataset, accounting for differences in their initial bias levels.
} affects the fairness of our CPO model, we use multiple different values across the three datasets. For CPO, the sampled vector of ideal embeddings serves directly as the action, allowing exact computation of the likelihood and KL terms. For PPO and REINFORCE, we use the embedding of the selected item as the action, providing an approximation of the item-selection likelihood. During evaluation, all methods use the Gaussian mean and select the highest-scoring items that have not yet been recommended.
In addition to the three RL models, we evaluate two fairness-aware baselines: (i) \textbf{bb}: the counterfactual-fairness re-ranking method from \cite{kheya2025biasvsbias}, which addresses category-level fairness across consumer and provider sides; (ii) \textbf{bp}: the \(U_{val}\) regularization constraint from \cite{10.5555/3294996.3295052}, which enforces group-level fairness for binary sensitive attributes on the consumer side.

 For the base model for both the fairness-aware baselines, we use a commonly used recommendation algorithm: Biased Matrix Factorization (MF) \cite{koren2009matrix}\footnote{Note that both \cite{kheya2024pursuitfairnessartificialintelligence} and \cite{10.5555/3294996.3295052} use MF as one of their models when conducting their experiments. We use the implementation of Cornac for this model and the re-ranking code provided by the authors of \cite{kheya2025biasvsbias}}. 
We tune hyperparameters across multiple configurations and select models based on HitRatio and NDCG (Normalized Discounted Cumulative Gain).
Existing fairness-aware models are not directly comparable under our evaluation setting. FairRec \cite{10.1007/978-3-030-47426-3_13} and FCPO \cite{10.1145/3437963.3441824} address only provider-side fairness, while FairSR \cite{10.1145/3495163} incorporates user attributes but optimizes Interaction Fairness rather than our fairness criteria. We evaluate bias using the metrics from Section \ref{sec:metrics}. For our RL models, recommendations are generated sequentially: one new item is recommended at each step based on the previous (\(N\)=5) interactions. 
\subsection{Datasets}
Our experiments are performed on ML100K \cite{10.1145/2827872}, ML1M \cite{10.1145/2827872} and LastFM1K, all previously used in long-term fairness studies \cite{10.1145/3695867,10.1145/3297662.3365798,10.1145/3406522.3446033, 10.1145/3495163}.We split each dataset 80:20 following \cite{10.1145/3437963.3441824} and consider Gender and Age as sensitive attributes. Gender is binary in these datasets, while Age has four classes. Items may belong to multiple categories.
For MovieLens, we apply 5-core filtering to users and items following \cite{10.1145/3696410.3714528,kheya2025biasvsbias}. For LastFM1K, we obtain track genres using the LastFM API \footnote{https://www.last.fm/api} 
to determine the genres of the track based on trackid and artistid\footnote{We only retain the most active users and artists by defining them based on exceeding the 85th percentile. Additionally, we only use the last timestamp of a user-track interaction to focus on recent and active behavior. For generating user and item embeddings using the PMF model, we use \cite{bunga2021implicit} to turn the implicit feedback (number of times tracks are played) to ratings (0-5). }.

\begin{table*}[t]
\centering
\caption{We report performance and bias values for all models and fairness-aware baselines across datasets. MF\_bp results for Age are omitted because the model supports only binary sensitive attributes, whereas Age is multi-valued.
 }
\label{tab:baselines_all}
\resizebox{1\columnwidth}{!}{%
\begin{tabular}{lllllllllllllllll}
                                                          
                                                               \multicolumn{17}{c}{\textbf{ML1M}}                           \\ \hline
\multicolumn{1}{|l|}{}       & \multicolumn{8}{l|}{\textbf{\cellcolor{blue!20}REINFORCE}}                                                                                                                                                                                                                                                        & \multicolumn{8}{l|}{\textbf{\cellcolor{blue!20}PPO}}                                                                                                                                                                                                                                                              \\ \cline{2-17}
\multicolumn{1}{|l|}{}       & \multicolumn{2}{l|}{NDCG$\uparrow$}                                                   & \multicolumn{2}{l|}{HR$\uparrow$}                                                     & \multicolumn{2}{l|}{SPBL$\downarrow$}                                   & \multicolumn{2}{l|}{SPB$\downarrow$}                                    & \multicolumn{2}{l|}{NDCG$\uparrow$}                                                   & \multicolumn{2}{l|}{HR$\uparrow$}                                                     & \multicolumn{2}{l|}{SPBL$\downarrow$}                                   & \multicolumn{2}{l|}{SPB$\downarrow$}                                    \\ \cline{2-17}
\multicolumn{1}{|l|}{}       & \multicolumn{1}{l|}{ Orig.}                   & \multicolumn{1}{l|}{ Fair}    & \multicolumn{1}{l|}{ Orig.}                   & \multicolumn{1}{l|}{ Fair}    & \multicolumn{1}{l|}{ Orig.}   & \multicolumn{1}{l|}{ Fair}    & \multicolumn{1}{l|}{ Orig.}   & \multicolumn{1}{l|}{ Fair}    & \multicolumn{1}{l|}{ Orig.}                   & \multicolumn{1}{l|}{ Fair}    & \multicolumn{1}{l|}{ Orig.}                   & \multicolumn{1}{l|}{ Fair}    & \multicolumn{1}{l|}{ Orig.}   & \multicolumn{1}{l|}{ Fair}    & \multicolumn{1}{l|}{ Orig.}   & \multicolumn{1}{l|}{ Fair}    \\ \hline
\multicolumn{1}{|l|}{Gender} & \multicolumn{1}{l|}{\multirow{2}{*}{0.0712}} & \multicolumn{1}{l|}{0.0690}  & \multicolumn{1}{l|}{\multirow{2}{*}{0.7055}} & \multicolumn{1}{l|}{0.6793}  & \multicolumn{1}{l|}{0.0659}  & \multicolumn{1}{l|}{0.0760} & \multicolumn{1}{l|}{1.2602}  & \multicolumn{1}{l|}{1.2426}  & \multicolumn{1}{l|}{\multirow{2}{*}{\textbf{0.0728}}} & \multicolumn{1}{l|}{ 0.0449}  & \multicolumn{1}{l|}{\multirow{2}{*}{\underline{0.7094}}} & \multicolumn{1}{l|}{    0.5932}  & \multicolumn{1}{l|}{0.0183}  & \multicolumn{1}{l|}{\underline{-0.2057}} & \multicolumn{1}{l|}{1.2248}  & \multicolumn{1}{l|}{\textbf{1.0265}}  \\ \cline{1-1} \cline{3-3} \cline{5-9} \cline{11-11} \cline{13-17} 
\multicolumn{1}{|l|}{Age}    & \multicolumn{1}{l|}{}                        & \multicolumn{1}{l|}{ 0.0533}  & \multicolumn{1}{l|}{}                        & \multicolumn{1}{l|}{ 0.6530}  & \multicolumn{1}{l|}{0.1544} & \multicolumn{1}{l|}{\underline{ -0.7004}} & \multicolumn{1}{l|}{2.3001}  & \multicolumn{1}{l|}{\underline{1.7920}}  & \multicolumn{1}{l|}{}                        & \multicolumn{1}{l|}{0.0456}  & \multicolumn{1}{l|}{}                        & \multicolumn{1}{l|}{ 0.5727}  & \multicolumn{1}{l|}{0.0066} & \multicolumn{1}{l|}{-0.2539} & \multicolumn{1}{l|}{2.2405}  & \multicolumn{1}{l|}{2.0304}  \\ \hline
\multicolumn{1}{|l|}{}       & \multicolumn{8}{l|}{\textbf{\cellcolor{purple!10}MF\_bb}}                                                                                                                                                                                                                                                           & \multicolumn{8}{l|}{\textbf{\cellcolor{purple!10}MF\_bp}}                                                                                                                                                                                                                                                           \\ \cline{2-17}
\multicolumn{1}{|l|}{}       & \multicolumn{2}{l|}{NDCG$\uparrow$}                                                   & \multicolumn{2}{l|}{HR$\uparrow$}                                                     & \multicolumn{2}{l|}{SPBL$\downarrow$}                                   & \multicolumn{2}{l|}{SPB$\downarrow$}                                    & \multicolumn{2}{l|}{NDCG$\uparrow$}                                                   & \multicolumn{2}{l|}{HR$\uparrow$}                                                     & \multicolumn{2}{l|}{SPBL$\downarrow$}                                   & \multicolumn{2}{l|}{SPB$\downarrow$}                                    \\ \cline{2-17}
\multicolumn{1}{|l|}{}       & \multicolumn{1}{l|}{ Orig.}                   & \multicolumn{1}{l|}{ Fair}    & \multicolumn{1}{l|}{ Orig.}                   & \multicolumn{1}{l|}{ Fair}    & \multicolumn{1}{l|}{ Orig.}   & \multicolumn{1}{l|}{ Fair}    & \multicolumn{1}{l|}{ Orig.}   & \multicolumn{1}{l|}{ Fair}    & \multicolumn{1}{l|}{ Orig.}                   & \multicolumn{1}{l|}{ Fair}    & \multicolumn{1}{l|}{ Orig.}                   & \multicolumn{1}{l|}{ Fair}    & \multicolumn{1}{l|}{ Orig.}   & \multicolumn{1}{l|}{ Fair}    & \multicolumn{1}{l|}{ Orig.}   & \multicolumn{1}{l|}{ Fair}    \\ \hline
\multicolumn{1}{|l|}{Gender} & \multicolumn{1}{l|}{\multirow{2}{*}{0.0517}} & \multicolumn{1}{l|}{0.0521}  & \multicolumn{1}{l|}{\multirow{2}{*}{0.5651}} & \multicolumn{1}{l|}{0.5874}  & \multicolumn{1}{l|}{-0.1292} & \multicolumn{1}{l|}{-0.1770} & \multicolumn{1}{l|}{1.1288}  & \multicolumn{1}{l|}{1.0895}  & \multicolumn{1}{l|}{0.0517}                  & \multicolumn{1}{l|}{0.0491}  & \multicolumn{1}{l|}{0.5651}                  & \multicolumn{1}{l|}{0.5488}  & \multicolumn{1}{l|}{-0.1292} & \multicolumn{1}{l|}{\textbf{-0.2066}} & \multicolumn{1}{l|}{1.1288}  & \multicolumn{1}{l|}{\underline{1.0809}}  \\ \cline{1-1} \cline{3-3} \cline{5-17} 
\multicolumn{1}{|l|}{Age}    & \multicolumn{1}{l|}{}                        & \multicolumn{1}{l|}{0.0533}  & \multicolumn{1}{l|}{}                        & \multicolumn{1}{l|}{0.5917}  & \multicolumn{1}{l|}{-0.5494} & \multicolumn{1}{l|}{-0.4320} & \multicolumn{1}{l|}{1.8646}  & \multicolumn{1}{l|}{1.9966}  & \multicolumn{1}{l|}{-}                       & \multicolumn{1}{l|}{-}       & \multicolumn{1}{l|}{-}                       & \multicolumn{1}{l|}{-}       & \multicolumn{1}{l|}{-}       & \multicolumn{1}{l|}{-}       & \multicolumn{1}{l|}{-}       & \multicolumn{1}{l|}{-}  
\\ \hline
   \multicolumn{1}{|l|}{}       & \multicolumn{16}{l|}{\textbf{\cellcolor{blue!20}CPO}}                                                                                                                                                                                                                                                          \\ \cline{2-17}         
\multicolumn{1}{|l|}{}       & \multicolumn{4}{l|}{NDCG$\uparrow$}                                                                                                                                 & \multicolumn{4}{l|}{HR$\uparrow$}                                                                                                   & \multicolumn{4}{l|}{SPBL$\downarrow$}                                                                                                                                 & \multicolumn{4}{l|}{SPB$\downarrow$}                                                                                                 \\ \cline{2-17}
\multicolumn{1}{|l|}{}       & \multicolumn{1}{l|}{$\alpha'$=0.60}                 & \multicolumn{1}{l|}{$\alpha'$=0.55} & \multicolumn{1}{l|}{$\alpha'$=0.50}                 & \multicolumn{1}{l|}{$\alpha'$=0.45} & \multicolumn{1}{l|}{$\alpha'$=0.60} & \multicolumn{1}{l|}{$\alpha'$=0.55} & \multicolumn{1}{l|}{$\alpha'$=0.50} & \multicolumn{1}{l|}{$\alpha'$=0.45} & \multicolumn{1}{l|}{$\alpha'$=0.60}                 & \multicolumn{1}{l|}{$\alpha'$=0.55} & \multicolumn{1}{l|}{$\alpha'$=0.50}                 & \multicolumn{1}{l|}{$\alpha'$=0.45} & \multicolumn{1}{l|}{$\alpha'$=0.60} & \multicolumn{1}{l|}{$\alpha'$=0.55} & \multicolumn{1}{l|}{$\alpha'$=0.50} & \multicolumn{1}{l|}{$\alpha'$=0.45} \\ \hline
\multicolumn{1}{|l|}{Gender} & \multicolumn{1}{l|}{\underline{0.0725} }                 & \multicolumn{1}{l|}{ 0.0696}  & \multicolumn{1}{l|}{ 0.0705}                  & \multicolumn{1}{l|}{0.0661}  & \multicolumn{1}{l|}{\textbf{0.7213 } }  & \multicolumn{1}{l|}{0.7015}  & \multicolumn{1}{l|}{0.6998}  & \multicolumn{1}{l|}{0.6714}                  & \multicolumn{1}{l|}{0.0133 } & \multicolumn{1}{l|}{ 0.0043}                 & \multicolumn{1}{l|}{ -0.0142}& \multicolumn{1}{l|}{ -0.0836}  & \multicolumn{1}{l|}{1.2274 }  & \multicolumn{1}{l|}{1.2179 }  & \multicolumn{1}{l|}{  1.2021 }  & \multicolumn{1}{l|}{1.1355}  \\ \hline
\multicolumn{1}{|l|}{Age}    & \multicolumn{1}{l|}{ 0.0709}                  & \multicolumn{1}{l|}{0.0731}  & \multicolumn{1}{l|}{ 0.0676}                  & \multicolumn{1}{l|}{ 0.0221}  & \multicolumn{1}{l|}{ 0.7114}  & \multicolumn{1}{l|}{0.7169}  & \multicolumn{1}{l|}{ 0.6667}  & \multicolumn{1}{l|}{0.405}  & \multicolumn{1}{l|}{-0.1415}                 & \multicolumn{1}{l|}{-0.1833} & \multicolumn{1}{l|}{-0.4210}                 & \multicolumn{1}{l|}{\textbf{-1.0054}} & \multicolumn{1}{l|}{2.2105}  & \multicolumn{1}{l|}{2.1556}  & \multicolumn{1}{l|}{1.9957}  & \multicolumn{1}{l|}{ \textbf{1.5433}}                                                                             

\\ \hline \multicolumn{17}{c}{\textbf{LastFM}} \\ \hline
                                                                              \multicolumn{1}{|l|}{}       & \multicolumn{8}{l|}{\textbf{\cellcolor{blue!20}REINFORCE}}                                       & \multicolumn{8}{l|}{\textbf{\cellcolor{blue!20}PPO}}                 \\ \cline{2-17}
\multicolumn{1}{|l|}{}       & \multicolumn{2}{l|}{NDCG$\uparrow$}                                                   & \multicolumn{2}{l|}{HR$\uparrow$}                                                     & \multicolumn{2}{l|}{SPBL$\downarrow$}                                   & \multicolumn{2}{l|}{SPB$\downarrow$}                                    & \multicolumn{2}{l|}{NDCG$\uparrow$}                                                   & \multicolumn{2}{l|}{HR$\uparrow$}                                                     & \multicolumn{2}{l|}{SPBL$\downarrow$}                                   & \multicolumn{2}{l|}{SPB$\downarrow$}                                    \\ \cline{2-17}
\multicolumn{1}{|l|}{}       & \multicolumn{1}{l|}{ Orig.}                   & \multicolumn{1}{l|}{ Fair}    & \multicolumn{1}{l|}{ Orig.}                   & \multicolumn{1}{l|}{ Fair}    & \multicolumn{1}{l|}{ Orig.}   & \multicolumn{1}{l|}{ Fair}    & \multicolumn{1}{l|}{ Orig.}   & \multicolumn{1}{l|}{ Fair}    & \multicolumn{1}{l|}{ Orig.}                   & \multicolumn{1}{l|}{ Fair}    & \multicolumn{1}{l|}{ Orig.}                   & \multicolumn{1}{l|}{ Fair}    & \multicolumn{1}{l|}{ Orig.}   & \multicolumn{1}{l|}{ Fair}    & \multicolumn{1}{l|}{ Orig.}   & \multicolumn{1}{l|}{ Fair}    \\ \hline
\multicolumn{1}{|l|}{Gender} & \multicolumn{1}{l|}{0.0197}                  & \multicolumn{1}{l|}{ 0.0198}  & \multicolumn{1}{l|}{0.5469}                  & \multicolumn{1}{l|}{0.3672}  & \multicolumn{1}{l|}{0.1347}  & \multicolumn{1}{l|}{\underline{-0.4912}}  & \multicolumn{1}{l|}{1.5947}  & \multicolumn{1}{l|}{\underline{ 1.1295}}  & \multicolumn{1}{l|}{0.0210}                  & \multicolumn{1}{l|}{ 0.0188}  & \multicolumn{1}{l|}{0.6094}                  & \multicolumn{1}{l|}{ 0.5313}  & \multicolumn{1}{l|}{0.1013}  & \multicolumn{1}{l|}{0.0227}  & \multicolumn{1}{l|}{1.5688}  & \multicolumn{1}{l|}{1.5101}  \\ \hline
\multicolumn{1}{|l|}{}       & \multicolumn{8}{l|}{\textbf{\cellcolor{purple!10}MF\_bb}}                                                                                                                                                                                                                                                           & \multicolumn{8}{l|}{\textbf{\cellcolor{purple!10}MF\_bp}}                                                                                                                                                                                                                                                           \\ \cline{2-17}
\multicolumn{1}{|l|}{}       & \multicolumn{2}{l|}{NDCG$\uparrow$}                                                   & \multicolumn{2}{l|}{HR$\uparrow$}                                                     & \multicolumn{2}{l|}{SPBL$\downarrow$}                                   & \multicolumn{2}{l|}{SPB$\downarrow$}                                    & \multicolumn{2}{l|}{NDCG$\uparrow$}                                                   & \multicolumn{2}{l|}{HR$\uparrow$}                                                     & \multicolumn{2}{l|}{SPBL$\downarrow$}                                   & \multicolumn{2}{l|}{SPB$\downarrow$}                                    \\ \cline{2-17}
\multicolumn{1}{|l|}{}       & \multicolumn{1}{l|}{ Orig.}                   & \multicolumn{1}{l|}{ Fair}    & \multicolumn{1}{l|}{ Orig.}                   & \multicolumn{1}{l|}{ Fair}    & \multicolumn{1}{l|}{ Orig.}   & \multicolumn{1}{l|}{ Fair}    & \multicolumn{1}{l|}{ Orig.}   & \multicolumn{1}{l|}{ Fair}    & \multicolumn{1}{l|}{ Orig.}                   & \multicolumn{1}{l|}{ Fair}    & \multicolumn{1}{l|}{ Orig.}                   & \multicolumn{1}{l|}{ Fair}    & \multicolumn{1}{l|}{ Orig.}   & \multicolumn{1}{l|}{ Fair}    & \multicolumn{1}{l|}{ Orig.}   & \multicolumn{1}{l|}{ Fair}    \\ \hline
\multicolumn{1}{|l|}{Gender} & \multicolumn{1}{l|}{0.0255 }                & \multicolumn{1}{l|}{\underline{0.0265}}  & \multicolumn{1}{l|}{\underline{0.6406}}                  & \multicolumn{1}{l|}{\textbf{0.6719}}  & \multicolumn{1}{l|}{0.0547}  & \multicolumn{1}{l|}{-0.0436} & \multicolumn{1}{l|}{1.5329}  & \multicolumn{1}{l|}{1.4591}  & \multicolumn{1}{l|}{0.0255}                 & \multicolumn{1}{l|}{0.0234}  & \multicolumn{1}{l|}{\underline{0.6406}  }                & \multicolumn{1}{l|}{0.6172}  & \multicolumn{1}{l|}{0.0547}  & \multicolumn{1}{l|}{-0.0430} & \multicolumn{1}{l|}{1.5329}  & \multicolumn{1}{l|}{1.4608}  \\ \hline

\multicolumn{1}{|l|}{}       & \multicolumn{16}{l|}{\textbf{\cellcolor{blue!20}CPO}}                                                                                                                           \\ \cline{2-17}
\multicolumn{1}{|l|}{}       & \multicolumn{4}{l|}{NDCG$\uparrow$}                                                                                                                                 & \multicolumn{4}{l|}{HR$\uparrow$}                                                                                                   & \multicolumn{4}{l|}{SPBL$\downarrow$}                                                                                                                                 & \multicolumn{4}{l|}{SPB$\downarrow$}                                                                                                  \\ \cline{2-17}
\multicolumn{1}{|l|}{}       & \multicolumn{1}{l|}{$\alpha'$=0.80}                 & \multicolumn{1}{l|}{$\alpha'$=0.75} & \multicolumn{1}{l|}{$\alpha'$=0.70}                 & \multicolumn{1}{l|}{$\alpha'$=0.65} & \multicolumn{1}{l|}{$\alpha'$=0.80} & \multicolumn{1}{l|}{$\alpha'$=0.75} & \multicolumn{1}{l|}{$\alpha'$=0.70} & \multicolumn{1}{l|}{$\alpha'$=0.65} & \multicolumn{1}{l|}{$\alpha'$=0.80}                 & \multicolumn{1}{l|}{$\alpha'$=0.75} & \multicolumn{1}{l|}{$\alpha'$=0.70}                 & \multicolumn{1}{l|}{$\alpha'$=0.65} & \multicolumn{1}{l|}{$\alpha'$=0.80} & \multicolumn{1}{l|}{$\alpha'$=0.75} & \multicolumn{1}{l|}{$\alpha'$=0.70} & \multicolumn{1}{l|}{$\alpha'$=0.65} \\ \hline
\multicolumn{1}{|l|}{Gender} & \multicolumn{1}{l|}{0.02092}                  & \multicolumn{1}{l|}{0.0215}  & \multicolumn{1}{l|}{0.02436}                  & \multicolumn{1}{l|}{\textbf{0.0493}}  & \multicolumn{1}{l|}{0.5469}  & \multicolumn{1}{l|}{0.5703}  & \multicolumn{1}{l|}{0.4375}  & \multicolumn{1}{l|}{0.0938}   & \multicolumn{1}{l|}{0.1315}                 & \multicolumn{1}{l|}{0.1862} & \multicolumn{1}{l|}{ -0.4124}                 & \multicolumn{1}{l|}{ \textbf{-1.9300}} & \multicolumn{1}{l|}{1.5922}  & \multicolumn{1}{l|}{1.6233}  & \multicolumn{1}{l|}{1.1858}  & \multicolumn{1}{l|}{\textbf{0.0538}} \\ \hline

 \multicolumn{17}{c}{\textbf{ML100K}} \\ \hline \multicolumn{1}{|l|}{}       & \multicolumn{8}{l|}{\textbf{\cellcolor{blue!20}REINFORCE}}                                                                                                                                                                                                                                                        & \multicolumn{8}{l|}{\textbf{\cellcolor{blue!20}PPO}}                                                                                                                                                                                                                                                              \\ \cline{2-17}
\multicolumn{1}{|l|}{}       & \multicolumn{2}{l|}{NDCG$\uparrow$}                                                   & \multicolumn{2}{l|}{HR$\uparrow$}                                                     & \multicolumn{2}{l|}{SPBL$\downarrow$}                                   & \multicolumn{2}{l|}{SPB$\downarrow$}                                    & \multicolumn{2}{l|}{NDCG$\uparrow$}                                                   & \multicolumn{2}{l|}{HR$\uparrow$}                                                     & \multicolumn{2}{l|}{SPBL$\downarrow$}                                   & \multicolumn{2}{l|}{SPB$\downarrow$}                                    \\ \cline{2-17}
\multicolumn{1}{|l|}{}       & \multicolumn{1}{l|}{ Orig.}                   & \multicolumn{1}{l|}{ Fair}    & \multicolumn{1}{l|}{ Orig.}                   & \multicolumn{1}{l|}{ Fair}    & \multicolumn{1}{l|}{ Orig.}   & \multicolumn{1}{l|}{ Fair}    & \multicolumn{1}{l|}{ Orig.}   & \multicolumn{1}{l|}{ Fair}    & \multicolumn{1}{l|}{ Orig.}                   & \multicolumn{1}{l|}{ Fair}    & \multicolumn{1}{l|}{ Orig.}                   & \multicolumn{1}{l|}{ Fair}    & \multicolumn{1}{l|}{ Orig.}   & \multicolumn{1}{l|}{ Fair}    & \multicolumn{1}{l|}{ Orig.}   & \multicolumn{1}{l|}{ Fair}    \\ \hline
\multicolumn{1}{|l|}{Gender} & \multicolumn{1}{l|}{\multirow{2}{*}{\textbf{ 0.0822}}} & \multicolumn{1}{l|}{ 0.0696}  & \multicolumn{1}{l|}{\multirow{2}{*}{ 0.7127}} & \multicolumn{1}{l|}{ 0.6967}  & \multicolumn{1}{l|}{0.2682}  & \multicolumn{1}{l|}{0.0878}  & \multicolumn{1}{l|}{1.2801}  & \multicolumn{1}{l|}{ 1.0802}  & \multicolumn{1}{l|}{\multirow{2}{*}{\underline{0.0789}}} & \multicolumn{1}{l|}{0.0631}  & \multicolumn{1}{l|}{\multirow{2}{*}{\textbf{0.7306}}} & \multicolumn{1}{l|}{0.6988}  & \multicolumn{1}{l|}{ 0.3840}  & \multicolumn{1}{l|}{0.2160}  & \multicolumn{1}{l|}{1.3417}  & \multicolumn{1}{l|}{1.1420}  \\ \cline{1-1} \cline{3-3} \cline{5-9} \cline{11-11} \cline{13-17} 
\multicolumn{1}{|l|}{Age}    & \multicolumn{1}{l|}{}                        & \multicolumn{1}{l|}{0.0690}  & \multicolumn{1}{l|}{}                        & \multicolumn{1}{l|}{ 0.7105}  & \multicolumn{1}{l|}{-0.2116} & \multicolumn{1}{l|}{-1.3230} & \multicolumn{1}{l|}{1.9651}  & \multicolumn{1}{l|}{1.4988} & \multicolumn{1}{l|}{}                        & \multicolumn{1}{l|}{ 0.0612}  & \multicolumn{1}{l|}{}                        & \multicolumn{1}{l|}{0.6755}  & \multicolumn{1}{l|}{0.0973}  & \multicolumn{1}{l|}{\textbf{-1.5890}} & \multicolumn{1}{l|}{2.0980}  & \multicolumn{1}{l|}{\textbf{1.3856}}  \\ \hline
\multicolumn{1}{|l|}{}       & \multicolumn{8}{l|}
{\textbf{\cellcolor{purple!10}MF\_bb}}                                                           & \multicolumn{8}{l|}{\textbf{\cellcolor{purple!10}MF\_bp}}                                     \\ \cline{2-17}
\multicolumn{1}{|l|}{}       & \multicolumn{2}{l|}{NDCG$\uparrow$}                                                   & \multicolumn{2}{l|}{HR$\uparrow$}                                                     & \multicolumn{2}{l|}{SPBL$\downarrow$}                                   & \multicolumn{2}{l|}{SPB}                                    & \multicolumn{2}{l|}{NDCG$\uparrow$}                                                   & \multicolumn{2}{l|}{HR$\uparrow$}                                                     & \multicolumn{2}{l|}{SPBL$\downarrow$}                                   & \multicolumn{2}{l|}{SPB$\downarrow$}                                    \\ \cline{2-17}
\multicolumn{1}{|l|}{}       & \multicolumn{1}{l|}{ Orig.}                   & \multicolumn{1}{l|}{ Fair}    & \multicolumn{1}{l|}{ Orig.}                   & \multicolumn{1}{l|}{ Fair}    & \multicolumn{1}{l|}{ Orig.}   & \multicolumn{1}{l|}{ Fair}    & \multicolumn{1}{l|}{ Orig.}   & \multicolumn{1}{l|}{ Fair}    & \multicolumn{1}{l|}{ Orig.}                   & \multicolumn{1}{l|}{ Fair}    & \multicolumn{1}{l|}{ Orig.}                   & \multicolumn{1}{l|}{ Fair}    & \multicolumn{1}{l|}{ Orig.}   & \multicolumn{1}{l|}{ Fair}    & \multicolumn{1}{l|}{ Orig.}   & \multicolumn{1}{l|}{ Fair}    \\ \hline
\multicolumn{1}{|l|}{Gender} & \multicolumn{1}{l|}{\multirow{2}{*}{0.0700}} & \multicolumn{1}{l|}{0.0715}  & \multicolumn{1}{l|}{\multirow{2}{*}{0.6628}} & \multicolumn{1}{l|}{0.6702}  & \multicolumn{1}{l|}{0.1347}  & \multicolumn{1}{l|}{0.1310}  & \multicolumn{1}{l|}{1.1810}  & \multicolumn{1}{l|}{1.1812}  & \multicolumn{1}{l|}{0.0700}                  & \multicolumn{1}{l|}{0.0701}  & \multicolumn{1}{l|}{0.6628}                  & \multicolumn{1}{l|}{0.6734}  & \multicolumn{1}{l|}{0.1347}  & \multicolumn{1}{l|}{0.1208}  & \multicolumn{1}{l|}{1.1810}  & \multicolumn{1}{l|}{1.1777}   \\ \cline{1-1} \cline{3-3} \cline{5-17} 
\multicolumn{1}{|l|}{Age}    & \multicolumn{1}{l|}{}                        & \multicolumn{1}{l|}{0.0714}  & \multicolumn{1}{l|}{}                        & \multicolumn{1}{l|}{0.6702}  & \multicolumn{1}{l|}{-0.3979} & \multicolumn{1}{l|}{-0.4478} & \multicolumn{1}{l|}{1.9146}  & \multicolumn{1}{l|}{1.8983}  & \multicolumn{1}{l|}{-}                       & \multicolumn{1}{l|}{-}       & \multicolumn{1}{l|}{-}                       & \multicolumn{1}{l|}{-}       & \multicolumn{1}{l|}{-}       & \multicolumn{1}{l|}{-}       & \multicolumn{1}{l|}{-}       & \multicolumn{1}{l|}{-}     \\ \hline

\multicolumn{1}{|l|}{}       & \multicolumn{16}{l|}{\textbf{\cellcolor{blue!20}CPO}}                                                                                                                                                                                                                                                                                                                                                                                         \\ \cline{2-17}
\multicolumn{1}{|l|}{}       & \multicolumn{4}{l|}{NDCG$\uparrow$}                                                                                                                                 & \multicolumn{4}{l|}{HR$\uparrow$}                                                                                                   & \multicolumn{4}{l|}{SPBL$\downarrow$}                                                                                                                                 & \multicolumn{4}{l|}{SPB$\downarrow$}                                                                                                  \\ \cline{2-17}
\multicolumn{1}{|l|}{}       & \multicolumn{1}{l|}{$\alpha'$=0.35}                 & \multicolumn{1}{l|}{$\alpha'$=0.30} & \multicolumn{1}{l|}{$\alpha'$=0.25}                 & \multicolumn{1}{l|}{$\alpha'$=0.20} & \multicolumn{1}{l|}{$\alpha'$=0.35} & \multicolumn{1}{l|}{$\alpha'$=0.30} & \multicolumn{1}{l|}{$\alpha'$=0.25} & \multicolumn{1}{l|}{$\alpha'$=0.20} & \multicolumn{1}{l|}{$\alpha'$=0.35}                 & \multicolumn{1}{l|}{$\alpha'$=0.30} & \multicolumn{1}{l|}{$\alpha'$=0.25}                 & \multicolumn{1}{l|}{$\alpha'$=0.20} & \multicolumn{1}{l|}{$\alpha'$=0.35} & \multicolumn{1}{l|}{$\alpha'$=0.30} & \multicolumn{1}{l|}{$\alpha'$=0.25} & \multicolumn{1}{l|}{$\alpha'$=0.20} \\ \hline
\multicolumn{1}{|l|}{Gender} & \multicolumn{1}{l|}{0.0574 }                  & \multicolumn{1}{l|}{0.0464}  & \multicolumn{1}{l|}{0.0460}                  & \multicolumn{1}{l|}{0.0475}  & \multicolumn{1}{l|}{\textbf{0.7306 }}  & \multicolumn{1}{l|}{0.6553}  & \multicolumn{1}{l|}{0.6681}  & \multicolumn{1}{l|}{0.6691}  & \multicolumn{1}{l|}{-0.0213}                  & \multicolumn{1}{l|}{ -0.0989}  & \multicolumn{1}{l|}{\underline{-0.1077}}                  & \multicolumn{1}{l|}{ \textbf{-0.1088}}  & \multicolumn{1}{l|}{1.0396}  & \multicolumn{1}{l|}{0.9862}  & \multicolumn{1}{l|}{\underline{0.9829} }  & \multicolumn{1}{l|}{\textbf{0.9814}}  \\ \hline
\multicolumn{1}{|l|}{Age}    & \multicolumn{1}{l|}{0.0781}                  & \multicolumn{1}{l|}{ 0.0715}  & \multicolumn{1}{l|}{0.0658}                  & \multicolumn{1}{l|}{0.0526}  & \multicolumn{1}{l|}{\underline{0.7190}  }  & \multicolumn{1}{l|}{0.7200}  & \multicolumn{1}{l|}{0.7041}  & \multicolumn{1}{l|}{0.6861}  & \multicolumn{1}{l|}{-0.2211  }                 & \multicolumn{1}{l|}{-0.7247} & \multicolumn{1}{l|}{-1.1453}                 & \multicolumn{1}{l|}{\underline{-1.3275}} & \multicolumn{1}{l|}{1.9768    }  & \multicolumn{1}{l|}{1.7487}  & \multicolumn{1}{l|}{1.5550}  & \multicolumn{1}{l|}{\underline{1.4667}} \\ \hline

\end{tabular}
}
\end{table*}
\subsection{Performance and Bias Evaluations}
 For our RL models, on average, the PPO and CPO models out-perform REINFORCE across all datasets in terms of performance, as shown in Table \ref{tab:baselines_all}. This is consistent with PPO's clipped updates, which promote stable learning and reduce the likelihood of divergence \cite{schulman2017proximal}. When the \(\alpha\) constraint is sufficiently loose, CPO behaves similarly to TRPO (Trust Region Policy Optimization) \cite{pmlr-v37-schulman15}, resulting in performance comparable to PPO. PPO and REINFORCE yield largely comparable bias values, suggesting that the choice of policy-gradient method has limited effect on learned disparities. Across models, Age shows higher bias than Gender, likely due to its larger number of discrete classes. LastFM also exhibits higher Gender bias, possibly because its larger interaction volume provides more opportunities to internalize and amplify training-data biases \cite{10.1145/3696410.3714528}. Negative SPBL values in some original models indicate that they do not amplify training-data bias, instead recommending less stereotypical items.
 \begin{figure*}[]
    \centering
    \includegraphics[width=0.8\textwidth]{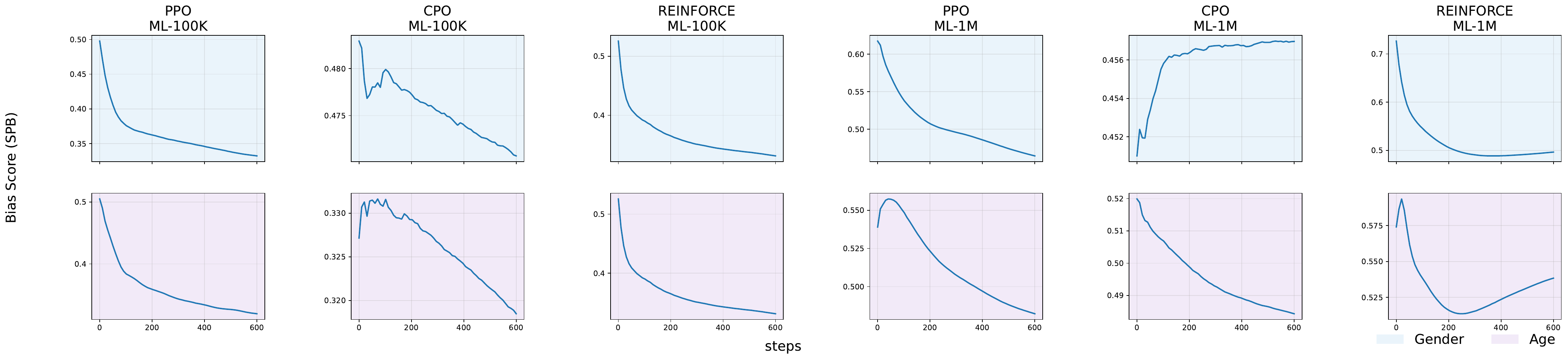}
    \caption{This plot shows how the bias score evolves over time for all the datasets. We did not include LastFM results because they show a similar trend, and we have a space constraint.}
    \label{fig:longterm}
\end{figure*}
To balance fairness and recommendation quality, we evaluate \(w\in[0.1,0.6]\) in increments of 0.1, comparing bias and NDCG. We cap \(w\) at 0.6 to prevent the fairness term from dominating. In most cases, \(w=0.2\)--\(0.4\) provides the best fairness-performance trade-off.
 As \(\alpha'\) tightens, CPO generally sacrifices accuracy to reduce bias, reflecting the fairness--utility trade-off. When \(\alpha'\) is too restrictive, HR can drop sharply as the agent may resort to trivial or overly constrained actions to satisfy an infeasible fairness target, severely sacrificing task performance. CPO achieves lower bias than the other models in most cases, supporting its effectiveness in finding policy updates that improve reward while satisfying the fairness constraint. This also provides a practical model-selection trade-off: CPO is preferable when lower bias is prioritized, while the fair PPO and REINFORCE variants offer better performance at the cost of slightly higher bias.

 This figure shows how the bias scores change over several time steps. Both PPO and REINFORCE models (without any fairness interventions) show an increase in bias over time. But for their fair counterparts, the bias scores stabilize as the time step grows. It is also important to note that the fair variants initially exhibit a slightly higher bias score than the original counterparts. However, as the recommendation steps progress, these models reduce bias more effectively. The bias scores drop below the original recommendation models quickly. This observation highlights the importance of evaluating fairness in a long-term setting, as short-term or static measurements can fail to capture the benefits of fairness-aware sequential models.

 Our models consistently outperform the static baselines in fairness, while the fairness term has little impact on recommendation quality. In most cases, RL models also outperform MF models, including their fair variants. For LastFM, MF may perform better because its 495,453 interactions allow effective embedding learning, whereas RL must learn policies from trajectories despite only 128 users. Finally, MF\_bb's fair variant can outperform the original because its fairness term may reduce overfitting \cite{kheya2025biasvsbias}.

 \subsection{Long-term fairness}\label{sec:longterm}
For the long-term testing simulation, we initialize the models with the well-trained parameters obtained in the previous subsection rather than random parameters. The parameters are then updated throughout testing to simulate an online learning setting, using a trajectory length of 10 as in the previous evaluation for 600 steps (60 trajectories). For PPO and REINFORCE, we set the fairness weight to 0.1. For CPO, we use the lowest \(\alpha'\) selected for each dataset from the previous subsection. As shown in Figure \ref{fig:longterm}, the bias scores drop over the number of steps. Bias may initially increase as the policy prioritizes reward, which can favor stereotypical recommendations. This trend for CPO can be due to the constraint becoming active only when the cost exceeds \(\alpha\). For CPO on ML1M Gender, the increase is minimal, especially given its low initial bias compared with PPO and REINFORCE. Thus, there is little room for further reduction. A similar increase during the later stages is observed for REINFORCE on ML1M. We hypothesize that this occurs because items stereotypically associated with particular age groups are recommended not only due to their demographic associations but also because they remain relevant. As these items gradually accumulate in users’ interaction histories, the resulting increase in bias alters the state representation, which in turn progressively steers future recommendations toward more stereotypical items.

\subsection{Effect of Recommendation Slate Size on Bias and Performance}
Our main experiments use a slate length of 1. We examine \(s_l \in {1,2,4,6,8,10}\) on ML100K using PPO for Gender and Age. At each step, the policy greedily selects the top-\(s_l\) items under the current state, producing final top-$k$ lists of equal size across settings.
As shown in Table \ref{tab:baselines_slot}, HitRatio increases with \(s_l\), as larger slates reach further down the policy's score ranking and therefore include more relevant items. In contrast, NDCG is highest at \(s_l=1\).
The underlying cause is how often the state advances. Consider a user whose
history ends in 1995, with relevant test items from 1995, 1996, and 1997. 
\begin{wraptable}[13]{r}{0.5\textwidth}
\centering
\caption{Performance and Bias values for the PPO model (no fairness term included) for the ML100K dataset for different slate lengths. All the values are computed for top-$k$ list where k=50. }
\label{tab:baselines_slot}
\resizebox{0.5\textwidth}{!}{%
\begin{tabular}{|l|l|l|ll|ll|}
\hline
\multirow{2}{*}{\(s_l\)} & \multirow{2}{*}{HR} & \multirow{2}{*}{NDCG} & \multicolumn{2}{l|}{Gender}          & \multicolumn{2}{l|}{Age}              \\ \cline{4-7} 
                      &                     &                       & \multicolumn{1}{l|}{SPBL}   & SPB    & \multicolumn{1}{l|}{SPBL}    & SPB    \\ \hline
1                     & 0.7306              & 0.0789                & \multicolumn{1}{l|}{0.3839} & 1.3417 & \multicolumn{1}{l|}{0.0973}  & 2.0980 \\ \hline
2                     & 0.7455              & 0.0608                & \multicolumn{1}{l|}{0.1494} & 1.1733 & \multicolumn{1}{l|}{-0.4151} & 1.8910 \\ \hline
4                     & 0.7455              & 0.0585                & \multicolumn{1}{l|}{0.2093} & 1.2063 & \multicolumn{1}{l|}{-0.4466} & 1.8706 \\ \hline
6                     & 0.7593         & 0.0581                & \multicolumn{1}{l|}{0.1884} & 1.1861 & \multicolumn{1}{l|}{-0.3766} & 1.8879 \\ \hline
8                     & 0.7752              & 0.0606                & \multicolumn{1}{l|}{0.1904} & 1.1727 & \multicolumn{1}{l|}{-0.6847} & 1.8000 \\ \hline
10                    & 0.7911              & 0.0628                & \multicolumn{1}{l|}{0.1023} & 1.1526 & \multicolumn{1}{l|}{-0.7795} &     1.7389   \\ \hline
\end{tabular}%
}
\end{wraptable} At
\(s_l=1\) the state advances at every step, so early steps rank 1995 items
highest and later items surface only as the temporal anchor moves forward. At
\(s_l=10\) the greedy loop fills an entire slate under a single fixed state, so
items from all three years can be captured in the first slate; the history then
jumps forward in one step, and the 1995 items may never be ranked highly again.
Shorter slates thus update the state more often and rank temporally nearby items
more accurately, favouring NDCG, while longer slates accumulate more relevant
items regardless of position, favouring HitRatio.
Bias decreases with slate length for both Age and Gender. Prior work on session-based recommendation similarly identifies list length as an important factor in diversity, with category-based diversity increasing as lists grow \cite{10.1145/3600226}. In our setting, larger slates force the policy to select beyond the highest-scoring, stereotypically aligned items, mechanically introducing greater diversity. They also require fewer state updates, reducing opportunities for sequential stereotypical drift.
\section{Conclusion}
In this work, we showed that fairness in recommendation is inherently temporal, as biases can accumulate through repeated user--item interactions. We introduced a category-aware temporal fairness constraint that jointly considers multi-valued sensitive attributes and item categories, and integrated it into reinforcement-learning-based recommenders to mitigate these long-term disparities.
Across datasets and architectures, our approach reduced long-term bias while maintaining competitive recommendation quality. PPO and REINFORCE achieved a strong fairness–utility balance, while CPO provided stricter fairness at a moderate performance cost. These findings highlight the importance of treating fairness as a sequential optimization problem rather than a one-time correction.
Overall, this work provides a unified framework for long-term, category-aware, consumer–provider fairness in recommender systems. A key limitation is that, although Section \ref{sec:longterm} simulates long-term deployment, user responses come from a static test set and do not adapt to recommendations. Thus, our results show reduced stereotypical exposure in policy outputs over time, but not changes in user behaviour or whether the feedback loop is broken in practice. This requires user-response simulation or online studies. Future work may explore extending this framework to richer user feedback signals and additional forms of dynamic bias beyond item categories.
{\let\thefootnote\relax\footnote{\textit{Generative AI Disclosure: The paper and ideas are the authors' own. LLMs were used only to paraphrase text for clarity.}}}

\appendix

\bibliographystyle{splncs04}
\bibliography{mybib}
\end{document}